\documentclass[sigconf]{acmart}

\renewcommand\footnotetextcopyrightpermission[1]{}
\usepackage{multirow}
\usepackage{bm}
\IfFileExists{libertine.sty}{}{\microtypesetup{expansion=false}}

\acmConference[KDD '27]{Proceedings of the 33rd ACM SIGKDD Conference on Knowledge Discovery and Data Mining}{August 2027}{}
\acmYear{2027}
\copyrightyear{2027}

\newcommand{\sg}{\operatorname{sg}}
\newcommand{\zscore}{\operatorname{ZScore}}
\newcommand{\centerop}{\operatorname{Center}}

\begin{document}

\title{Decoupling Individual Trend Modeling and Peer Deviation with Holding-Path Ranking Supervision for Daily Stock Selection}

\author{Zhengyang Fang}
\affiliation{%
  \institution{Beijing University of Posts and Telecommunications}
  \city{Beijing}
  \country{China}
}

\author{Zhongliang Yang}
\affiliation{%
  \institution{Beijing University of Posts and Telecommunications}
  \city{Beijing}
  \country{China}
}

\author{Linna Zhou}
\affiliation{%
  \institution{Beijing University of Posts and Telecommunications}
  \city{Beijing}
  \country{China}
}

\renewcommand{\shortauthors}{Fang, Yang, and Zhou}

\begin{abstract}
Isolated daily stock returns rarely reflect genuine relative strength; effective cross-sectional stock selection relies on both a stock's sustained price-volume trajectory and its relative comparison against the market and co-moving peers. Under the extremely low signal-to-noise ratio (SNR) of daily equity returns, however, existing end-to-end deep models that couple single-stock temporal encoding with cross-stock interaction in one jointly optimized network often suffer from cross-stock modules degenerating into cross-sectional smoothing and coupled noisy gradients corrupting single-stock temporal representations. Using strictly public daily price-volume data (Alpha158 factors and raw OHLCV candlestick series), we decouple individual trend modeling from cross-stock peer comparison in both network topology and backward gradient flow, unified by holding-path quality supervision. First, a self-supervised causal Transformer with window Reversible Instance Normalization (RevIN) is pretrained on 60-day raw candlestick series and frozen to provide daily morphological states, which join Alpha158 sequences in a weekly/monthly (5d/20d) dual-pooled GRU fused with a 28-dimensional market state to yield an individual-market prediction. Second, top-$K$ co-moving peers retrieved via 60-day return correlation feed an explicitly stop-gradient residual branch that models zero-mean peer deviation without backpropagating cross-stock noise into the individual-market trunk. Third, inspired by path log-signature geometry, a holding-path ranking loss combining holding trend return, signed path area, and step quadratic variation jointly supervises both predictions. Realistic 2022--2026 Qlib backtests enforcing A-share price limits, suspensions, lot rounding, and 26~bps round-trip costs achieve RankIC $+0.0817$ and $+13.63\%$ annualized net return ($+16.38\%$ excess, $-16.27\%$ max drawdown) on CSI~300, outperforming tree, sequential, and cross-stock baselines while scaling to $>5{,}000$ full A-share stocks ($+23.56\%$ net return) and zero-shot cross-universe transfer ($+19.71\%$).
\end{abstract}




\maketitle

\section{Introduction}
Cross-sectional stock selection ranks tradable equities at each rebalancing step according to expected relative performance over a target holding horizon~\cite{grinold2000active, yang2020qlib}. Because an isolated single-day price move is heavily masked by microstructure noise and market beta fluctuations, reliable selection signals depend on two complementary aspects: (i) an individual stock's \emph{sustained price-volume trajectory} across consecutive trading sessions, and (ii) \emph{relative comparison} against the broader market and economically linked co-moving stocks~\cite{feng2019temporal, xu2021hist, li2024master}.

Recent deep learning methods have evolved from standalone temporal encoders---including attention-based recurrent models~\cite{qin2017dual, feng2019enhancing}, multi-frequency networks~\cite{zhang2017stock}, and routing or Transformer backbones~\cite{lin2021learning, nie2023time}---to cross-stock relational architectures incorporating inter-stock message passing or cross-sectional attention~\cite{feng2019temporal, yoo2021accurate, xu2021hist, duan2022factorvae, li2024master}. Despite their expressiveness, optimizing single-stock temporal encoding and cross-stock interaction jointly within one coupled end-to-end network introduces two fundamental bottlenecks under the low SNR of daily equity returns:
\begin{itemize}
    \item \textbf{Cross-Sectional Smoothing Degeneration:} Placing cross-stock aggregation directly inside the main prediction pathway lets neighbor averaging act as a trivial variance-reduction shortcut under heavy label noise, causing cross-stock layers to smooth away genuine peer divergence.
    \item \textbf{Backward Gradient Interference:} During backpropagation, noisy return gradients propagate across inter-stock connections into every linked stock's temporal encoder, mixing idiosyncratic neighbor shocks into single-stock feature updates and destabilizing trend representation learning.
\end{itemize}
Moreover, supervising models solely with point-to-point terminal returns ignores intermediate holding trajectories: stocks with identical 5-day endpoint returns can differ sharply in drawdown and path volatility, causing a residual peer branch to confuse transient single-stock whipsaws with persistent peer outperformance.

Addressing these issues under a strictly public daily price-volume setup (Qlib Alpha158~\cite{yang2020qlib} and raw OHLCV candlestick series, without intraday ticks, fundamentals, or manual industry labels), we decouple individual-market trend modeling from cross-stock peer comparison in both structure and backward gradient flow, and unify training through holding-path quality supervision:
\begin{enumerate}
    \item \textbf{Self-Supervised Candlestick Pretraining \& Multi-Scale Individual-Market Modeling:} We pretrain and freeze a RevIN-equipped~\cite{kim2022reversible} causal Transformer on 60-day raw candlestick attributes strictly on the training split to extract clean daily morphological states, combine them with Alpha158 sequences in a weekly/\allowbreak monthly (5d/20d) pooled GRU, and fuse a 28-dimensional cross-sectional market state to form an uncorrupted individual-market prediction.
    \item \textbf{Structurally and Gradient-Decoupled Peer Residual Branch:} We retrieve top-$K$ co-moving peers via 60-day historical return correlations and apply explicit stop-gradient barriers to all incoming individual-market features, predictions, and market states, enabling a zero-initialized residual branch to isolate zero-mean relative peer divergence.
    \item \textbf{Log-Signature-Inspired Holding-Path Ranking Loss:} Inspired by path log-signature geometry~\cite{lyons2014rough, morrill2021neural}, we combine holding-period trend return, signed path area, and step quadratic variation into a path-quality ranking target that jointly guides both branches while suppressing erratic holding-period volatility.
\end{enumerate}

Evaluated over 2022--2026 (1,166 trading days) in Qlib's event-driven A-share simulator enforcing suspensions, $\pm 9.5\% / \pm 19.5\%$ price limits, lot rounding, and 26~bps round-trip costs, our method achieves RankIC $+0.0817$ and $+13.63\%$ annualized net return ($+16.38\%$ excess, $-16.27\%$ MaxDD) on CSI~300, scales to $>5{,}000$ full-market stocks ($+23.56\%$ net return), and transfers zero-shot from CSI~300 to the full market ($+19.71\%$ net return).

\section{Related Work}
\textbf{Temporal Deep Learning for Stock Forecasting.} Gradient-boosted trees such as XGBoost~\cite{chen2016xgboost} and LightGBM~\cite{ke2017lightgbm} remain strong tabular baselines on technical factors~\cite{yang2020qlib} but process daily snapshots independently. Sequential neural models capture temporal dynamics via multi-frequency decomposition (SFM~\cite{zhang2017stock}), recurrent attention (ALSTM~\cite{qin2017dual, feng2019enhancing}), temporal routing (TRA~\cite{lin2021learning}), distribution adaptation (DoubleAdapt~\cite{zhao2023doubleadapt}), instance normalization (RevIN~\cite{kim2022reversible}), and patch-wise Transformers (PatchTST~\cite{nie2023time}). Rather than fitting noisy future returns directly from raw price series, we first pretrain a label-free causal candlestick encoder to provide stable daily morphological states for multi-scale GRU trend pooling.

\textbf{Cross-Stock Relational and Market-Aware Ranking.} Prior relational models propagate features over predefined sector/supply-chain graphs (RSR~\cite{feng2019temporal}), data-axis stock attention with market context (DTML~\cite{yoo2021accurate}), predefined and latent concept graphs (HIST~\cite{xu2021hist}), dynamic factor VAEs (FactorVAE~\cite{duan2022factorvae}), or alternating intra-/inter-stock Transformers (MASTER~\cite{li2024master}). Because all of them backpropagate return gradients jointly through cross-stock and temporal layers, low daily SNR easily induces cross-sectional smoothing and gradient interference. Our approach avoids message-passing graphs altogether, retrieving peers directly from return co-movement and enforcing strict backward gradient isolation.

\textbf{Path Geometry and Risk-Adjusted Supervision.} Standard stock ranking losses supervise point-to-point terminal returns via MSE, pairwise ranking~\cite{feng2019temporal}, or cross-sectional IC~\cite{xu2021hist, duan2022factorvae}. Rough path theory~\cite{lyons2014rough} characterizes continuous streams via net increments, signed L\'evy areas, and quadratic variation, inspiring signature-based input transforms~\cite{kidger2019deep, morrill2021neural}. Instead of computing high-dimensional input signatures, we leverage low-order path geometry to formulate a holding-period supervision target that rewards steady convex appreciation and penalizes path roughness.

\section{Problem Formulation and Inputs}

\begin{figure*}[t]
    \centering
    \includegraphics[width=0.95\textwidth]{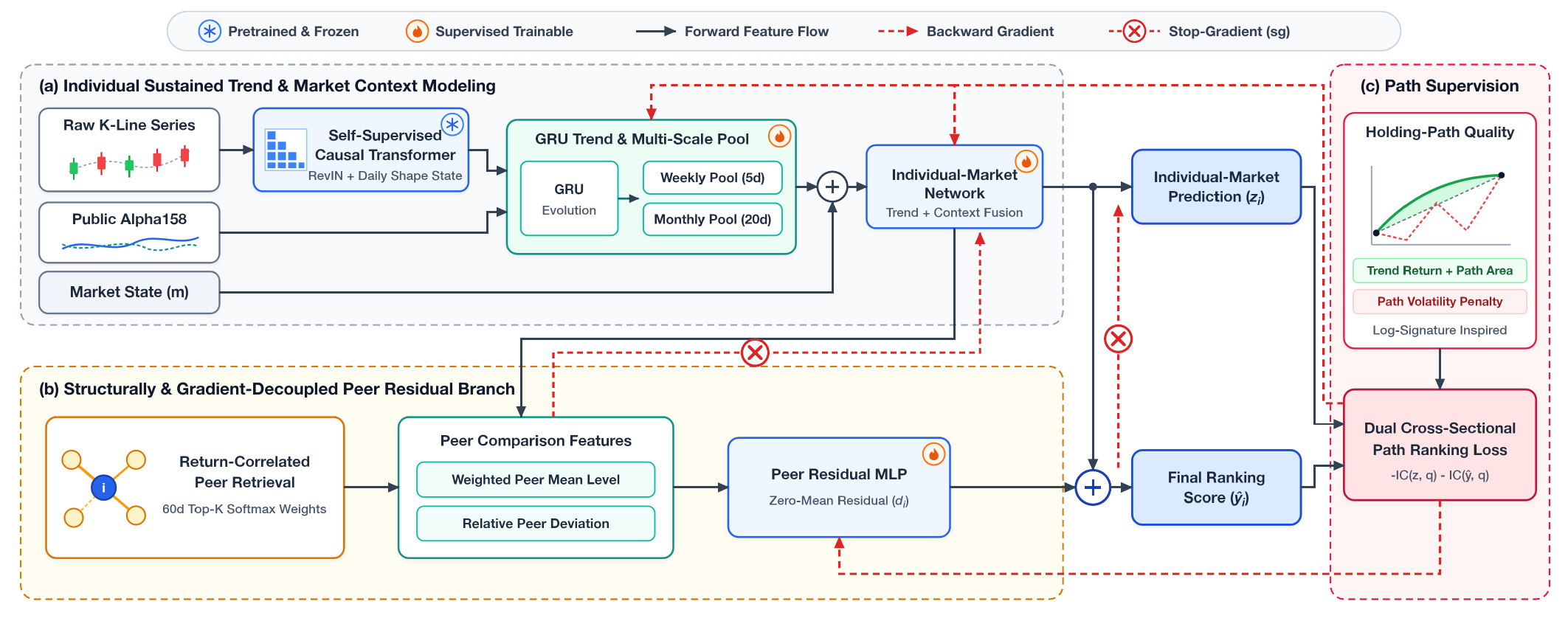}
    \caption{Semantic architecture and gradient topology of our framework. (a) A RevIN-equipped self-supervised causal Transformer extracts daily candlestick states, joining Alpha158 sequences in a 5d/20d multi-scale pooled GRU fused with market state $m$ to output individual-market prediction $z_i$. (b) Return-correlated peers feed a residual branch isolated by explicit stop-gradient ($\sg$) barriers (red crosses). (c) A holding-path ranking loss jointly supervises $z$ and $\hat{y}$.}
    \Description{Architecture diagram showing three modules: (a) individual sustained trend and market context modeling with frozen causal Transformer and 5d/20d pooled GRU, (b) structurally and gradient-decoupled peer residual branch with red cross stop-gradient barriers, and (c) log-signature-inspired dual cross-sectional holding-path ranking loss.}
    \label{fig:architecture}
\end{figure*}

\begin{table}[!ht]
\centering
\caption{Public daily price-volume inputs and ranking target.}
\label{tab:inputs}
\footnotesize
\setlength{\tabcolsep}{3.5pt}
\begin{tabular}{@{}lcp{0.52\columnwidth}@{}}
\toprule
\textbf{Input / Target} & \textbf{Shape} & \textbf{Specification} \\
\midrule
Raw K-Line $X_i$ & $60 \times 12$ & 12 OHLCV candlestick geometry, volume ratio, 5d range, and 20d volatility attributes \\
Alpha158 $A_i$ & $20 \times 158$ & Public Qlib daily price-volume technical factors (train-IQR scaled, clipped to $[-5,5]$) \\
Target Horizon & $H = 5\text{d}$ & Day-$t$ close score ranking tradable $[t+1, t+6]$ close-to-close holding paths \\
\bottomrule
\end{tabular}
\end{table}

We operate under a strict point-in-time (PIT) daily price-volume setting. On any trading day $t$, let $\mathcal{U}$ ($|\mathcal{U}| = N$) denote the active constituent universe with valid historical windows (omitting subscript $t$ on cross-sectional variables for clarity). Each stock $i \in \mathcal{U}$ receives two inputs observed up to day-$t$ close (Table~\ref{tab:inputs}):
\begin{enumerate}
    \item \textbf{60-Day Raw Candlestick Sequence} $X_i \in \mathbb{R}^{L \times 12}$ ($L=60$): Derived from raw daily OHLCV ($O, H^{\mathrm{hi}}, L^{\mathrm{lo}}, C, V^{\mathrm{vol}}$), consisting of seven single-day geometry features---log return $\ln(C_\tau/C_{\tau-1})$, amplitude $(H^{\mathrm{hi}}_\tau - L^{\mathrm{lo}}_\tau)/C_{\tau-1}$, real body $(C_\tau - O_\tau)/C_{\tau-1}$, upper shadow $(H^{\mathrm{hi}}_\tau - \max(O_\tau,C_\tau))/\allowbreak C_{\tau-1}$, lower shadow $(\min(O_\tau,C_\tau) - L^{\mathrm{lo}}_\tau)/\allowbreak C_{\tau-1}$, closing location $(C_\tau - L^{\mathrm{lo}}_\tau)/\allowbreak \max(H^{\mathrm{hi}}_\tau - L^{\mathrm{lo}}_\tau, \epsilon)$, and overnight gap $O_\tau/C_{\tau-1}-1$---plus five multi-day features aligned with weekly (5d) and monthly (20d) scales: log relative volume $\ln(1 + V^{\mathrm{vol}}_\tau / \overline{V}^{\mathrm{vol}}_{20,\tau})$, 5-day max pullback $\min_{k \in [0,4]}(C_{\tau-k}/\allowbreak H^{\mathrm{hi}}_{\tau-k}) - 1$, 5-day max rebound $\max_{k \in [0,4]}(C_{\tau-k}/\allowbreak L^{\mathrm{lo}}_{\tau-k}) - 1$, 5-day return $C_\tau/C_{\tau-5}-1$, and 20-day return standard deviation.
    \item \textbf{20-Day Public Alpha158 Sequence} $A_i \in \mathbb{R}^{T_s \times 158}$ ($T_s=20$): Standard Qlib technical indicators~\cite{yang2020qlib}. At the data hygiene layer, zero-volume suspended bars and division-by-epsilon explosions ($|\cdot| > 10^5$ on limit-locked zero-range days) are masked as non-finite before fitting median/IQR robust scalers strictly on the training split (clipped to $[-6,6]$ for $X_i$ and $[-5,5]$ for $A_i$).
\end{enumerate}
Scores $\{\hat{y}_i\}_{i \in \mathcal{U}}$ emitted after day-$t$ close execute over the tradable $H=5$ holding interval from day-$(t+1)$ close to day-$(t+6)$ close.

\section{Methodology}
As shown in Figure~\ref{fig:architecture}, our model comprises individual-market trend modeling (Figure~\ref{fig:architecture}a), a structurally and gradient-decoupled peer residual branch (Figure~\ref{fig:architecture}b), and holding-path supervision (Figure~\ref{fig:architecture}c).

\subsection{Individual Sustained Trend and Market Context Modeling}

\subsubsection{Self-Supervised Causal Candlestick State Pretraining}
To extract clean daily candlestick representations free of return-label noise while preserving local drift and volatility scales, we apply window Reversible Instance Normalization (RevIN)~\cite{kim2022reversible} to each 60-day window $X_i = [x_{i,1}, \dots, x_{i,L}]^\top \in \mathbb{R}^{60 \times 12}$, separating window mean $\mu_i \in \mathbb{R}^{12}$ and standard deviation $\sigma_i \in \mathbb{R}^{12}$ ($\epsilon = 10^{-5}$):
\begin{equation}
\begin{aligned}
    \mu_i &= \frac{1}{L}\sum_{\ell=1}^{L} x_{i,\ell}, \qquad
    \sigma_i = \sqrt{\frac{1}{L}\sum_{\ell=1}^{L}(x_{i,\ell}-\mu_i)^2 + \epsilon}, \\
    \tilde{x}_{i,\ell} &= (x_{i,\ell} - \mu_i) \oslash \sigma_i, \quad \ell = 1, \dots, L.
\end{aligned}
\end{equation}
Normalized tokens $\tilde{X}_i$ are projected to $d_{\mathrm{model}}=64$ with learnable positional embeddings and encoded by a 3-layer Pre-LayerNorm causal Transformer (4 heads, lower-triangular causal mask) into hidden states $[u_{i,1}, \dots, u_{i,L}]^\top \in \mathbb{R}^{L \times 64}$. During self-supervised pretraining---conducted \emph{strictly on the training split}---each prefix state $u_{i,\ell}$ reconstructs the next-day candlestick vector after RevIN denormalization:
\begin{equation}
\begin{aligned}
    \hat{x}_{i,\ell+1} &= \sigma_i \odot (W_{\mathrm{rec}} u_{i,\ell} + b_{\mathrm{rec}}) + \mu_i, \\
    \mathcal{L}_{\mathrm{pre}} &= \frac{1}{L-1}\sum_{\ell=1}^{L-1} \|\hat{x}_{i,\ell+1} - x_{i,\ell+1}\|_2^2.
\end{aligned}
\end{equation}
Freezing the pretrained encoder, we concatenate its terminal causal state $u_i = u_{i,L} \in \mathbb{R}^{64}$ with window mean and log-volatility to obtain the 88-dimensional daily morphological state (standardized via training-split statistics):
\begin{equation}
    s_i = \big[u_i \,\|\, \mu_i \,\|\, \ln \sigma_i\big] \in \mathbb{R}^{88}.
\end{equation}

\subsubsection{Multi-Scale GRU Trend Pooling and Market State Fusion}
To model how daily states evolve into a sustained trajectory, we concatenate 20-day Alpha158 sequences $A_i \in \mathbb{R}^{20 \times 158}$ with dimension-balanced morphological states $\gamma_s S_i \in \mathbb{R}^{20 \times 88}$ ($\gamma_s = \sqrt{88/158}$), project to width $128$, and pass through a 1-layer GRU ($d_g = 128$) yielding daily states $g_{i,1}, \dots, g_{i,20}$. We apply weekly (recent 5-day) and monthly (20-day) average pooling to capture both broader past trend posture and recent marginal shifts while damping single-day noise:
\begin{equation}
    \bar{g}_{i,5} = \frac{1}{5}\sum_{\tau=16}^{20} g_{i,\tau}, \qquad
    \bar{g}_{i,20} = \frac{1}{20}\sum_{\tau=1}^{20} g_{i,\tau}.
\end{equation}
Meanwhile, we summarize a 28-dimensional daily cross-sectional market vector $m_{\mathrm{raw}} \in \mathbb{R}^{28}$ containing the 12-dim cross-sectional mean and 12-dim dispersion of $\tilde{x}_{i,L}$, 1d and 5d volatility-scaled return breadth $\frac{1}{N}\sum_{i \in \mathcal{U}}\tanh(r_i / \sigma_i)$, and top-eigenvalue concentration ratios $\lambda_{\max}(\Sigma)/\operatorname{tr}(\Sigma)$ of 10-day return covariance and daily shape covariance. Encoded via a zero-initialized residual block $m = m_{\mathrm{raw}} + 0.5\,\mathrm{MLP}_{\mathrm{reg}}(m_{\mathrm{raw}})$, market context fuses additively ($\gamma_m = \sqrt{28/158}$) to yield individual-market representation $h_i \in \mathbb{R}^{64}$ and prediction $z_i \in \mathbb{R}$:
\begin{equation}
\begin{aligned}
    v_i &= W_g \big[\bar{g}_{i,5} \,\|\, \bar{g}_{i,20}\big] + b_g, \\
    h_i &= \mathrm{MLP}_{\mathrm{ind}}\big(v_i + \gamma_m W_m m\big), \qquad
    z_i = w_z^\top h_i + b_z.
\end{aligned}
\label{eq:ind_mkt}
\end{equation}
Crucially, Eq.~\eqref{eq:ind_mkt} involves zero inter-stock pairwise aggregation.

\subsection{Structurally and Gradient-Decoupled Peer Residual Branch}
On each trading day, we compute pairwise Pearson correlations $\rho_{ij}$ between 60-day historical log-return series $r_{i,1:L}$ across $i, j \in \mathcal{U}$ ($j \neq i$), retrieve the top-$K$ ($K=15$) co-moving peer set $\mathcal{N}(i)$, and form Softmax weights with temperature $\tau = 1/\sqrt{60}$:
\begin{equation}
\begin{aligned}
    \rho_{ij} &= \frac{(r_{i,1:L} - \bar{r}_i)^\top (r_{j,1:L} - \bar{r}_j)}{\|r_{i,1:L} - \bar{r}_i\|_2 \, \|r_{j,1:L} - \bar{r}_j\|_2}, \\
    \pi_{ij} &= \frac{\exp(\rho_{ij} / \tau)}{\sum_{k \in \mathcal{N}(i)} \exp(\rho_{ik} / \tau)}, \qquad j \in \mathcal{N}(i).
\end{aligned}
\end{equation}

Denoting the stop-gradient operator by $\sg(\cdot)$ and cross-sectional standardization across $\mathcal{U}$ by $\zscore(\cdot)$, we compute $\tilde{z}_i = \zscore(\sg(z_i))$ and aggregate peer mean prediction $\bar{z}_i$ and peer mean representation $\bar{h}_i$:
\begin{equation}
    \bar{z}_i = \sum_{j \in \mathcal{N}(i)} \pi_{ij} \tilde{z}_j, \qquad
    \bar{h}_i = \sum_{j \in \mathcal{N}(i)} \pi_{ij} \sg(h_j).
\end{equation}
Concatenating peer levels, stock $i$'s relative deviations from peers, and detached market context $\sg(m)$ (conditioning peer divergence on market regime without sending gradients to the market encoder), a zero-initialized $\mathrm{MLP}_{\mathrm{peer}}$ followed by cross-sectional zero-mean centering $\centerop(x_i) = x_i - \frac{1}{N}\sum_{k \in \mathcal{U}} x_k$ predicts the peer residual $d_i$:
\begin{align}
    u^{\mathrm{peer}}_i &= \big[\bar{z}_i \,\|\, \tilde{z}_i - \bar{z}_i \,\|\, \bar{h}_i \,\|\, \sg(h_i) - \bar{h}_i \,\|\, \sg(m)\big], \label{eq:peer_in} \\
    d_i &= \centerop\!\big(\mathrm{MLP}_{\mathrm{peer}}(u^{\mathrm{peer}}_i)\big), \qquad
    \hat{y}_i = \sg(z_i) + d_i. \label{eq:final_score}
\end{align}
At inference, $\hat{y}_i = z_i + d_i$ numerically. Cross-sectional centering enforces $\frac{1}{N}\sum_{i \in \mathcal{U}} d_i = 0$ daily, preventing global score drift and ensuring $d_i$ acts purely as a zero-sum relative peer adjustment.

\begin{table*}[t]
\centering
\caption{Out-of-sample comparison on CSI~300 (\texttt{2022-01-05} to \texttt{2026-10-30}, 1,166 trading days, 26~bps round-trip cost). Over this period, the CSI~300 index (\texttt{SH000300}) returned $-2.75\%$ annualized with $-39.74\%$ MaxDD. Best in bold, second-best underlined.}
\label{tab:csi300_main}
\small
\setlength{\tabcolsep}{5.2pt}
\begin{tabular}{@{}lcccccccccc@{}}
\toprule
\multirow{2}{*}{\textbf{Method}} & \multicolumn{4}{c}{\textbf{Cross-Sectional Ranking (5d Return)}} & \multicolumn{5}{c}{\textbf{Qlib \texttt{Top50-Drop5} Portfolio (26 bps)}} & \textbf{\texttt{Hold5d}} \\
\cmidrule(lr){2-5} \cmidrule(lr){6-10} \cmidrule(l){11-11}
 & \textbf{IC} & \textbf{RankIC} & \textbf{ICIR} & \textbf{RankICIR} & \textbf{Ann. Ret} & \textbf{Ann. Exc} & \textbf{IR} & \textbf{Sharpe} & \textbf{MaxDD} & \textbf{Ann. Ret} \\
\midrule
LightGBM~\cite{ke2017lightgbm} & $+0.0427$ & $+0.0560$ & $+0.2627$ & $+0.3597$ & $+7.22\%$ & $+9.97\%$ & $1.15$ & $0.40$ & $-30.07\%$ & $+0.31\%$ \\
GRU~\cite{cho2014learning} & $+0.0370$ & $+0.0468$ & $+0.2166$ & $+0.2925$ & $-0.98\%$ & $+1.77\%$ & $0.16$ & $-0.05$ & $-46.57\%$ & $-3.43\%$ \\
ALSTM~\cite{qin2017dual} & $+0.0342$ & $+0.0446$ & $+0.1936$ & $+0.2633$ & $-1.49\%$ & $+1.26\%$ & $0.11$ & $-0.07$ & $-45.98\%$ & $-2.54\%$ \\
Transformer~\cite{vaswani2017attention} & $+0.0376$ & $+0.0437$ & $+0.2781$ & $+0.3542$ & $+2.57\%$ & $+5.31\%$ & $0.58$ & $0.12$ & $-37.46\%$ & $-1.86\%$ \\
PatchTST~\cite{nie2023time} & $+0.0488$ & $+0.0589$ & $\underline{+0.2965}$ & $\underline{+0.3707}$ & $+6.28\%$ & $+9.03\%$ & $0.96$ & $0.34$ & $-31.19\%$ & $+3.54\%$ \\
DTML~\cite{yoo2021accurate} & $+0.0338$ & $+0.0443$ & $+0.1712$ & $+0.2343$ & $-0.86\%$ & $+1.89\%$ & $0.17$ & $-0.04$ & $-44.17\%$ & $+0.83\%$ \\
HIST~\cite{xu2021hist} & $\underline{+0.0540}$ & $+0.0590$ & $\mathbf{+0.3486}$ & $\mathbf{+0.3793}$ & $\underline{+9.41\%}$ & $\underline{+12.15\%}$ & $\underline{1.34}$ & $\underline{0.51}$ & $\underline{-24.53\%}$ & $\underline{+3.61\%}$ \\
MASTER~\cite{li2024master} & $+0.0533$ & $\underline{+0.0640}$ & $+0.2963$ & $+0.3500$ & $+5.96\%$ & $+8.71\%$ & $0.77$ & $0.28$ & $-32.29\%$ & $+0.18\%$ \\
\midrule
\textbf{Ours} & $\mathbf{+0.0626}$ & $\mathbf{+0.0817}$ & $+0.2838$ & $+0.3526$ & $\mathbf{+13.63\%}$ & $\mathbf{+16.38\%}$ & $\mathbf{1.39}$ & $\mathbf{0.79}$ & $\mathbf{-16.27\%}$ & $\mathbf{+6.93\%}$ \\
\bottomrule
\end{tabular}
\end{table*}

\begin{figure*}[t]
    \centering
    \includegraphics[width=0.92\textwidth]{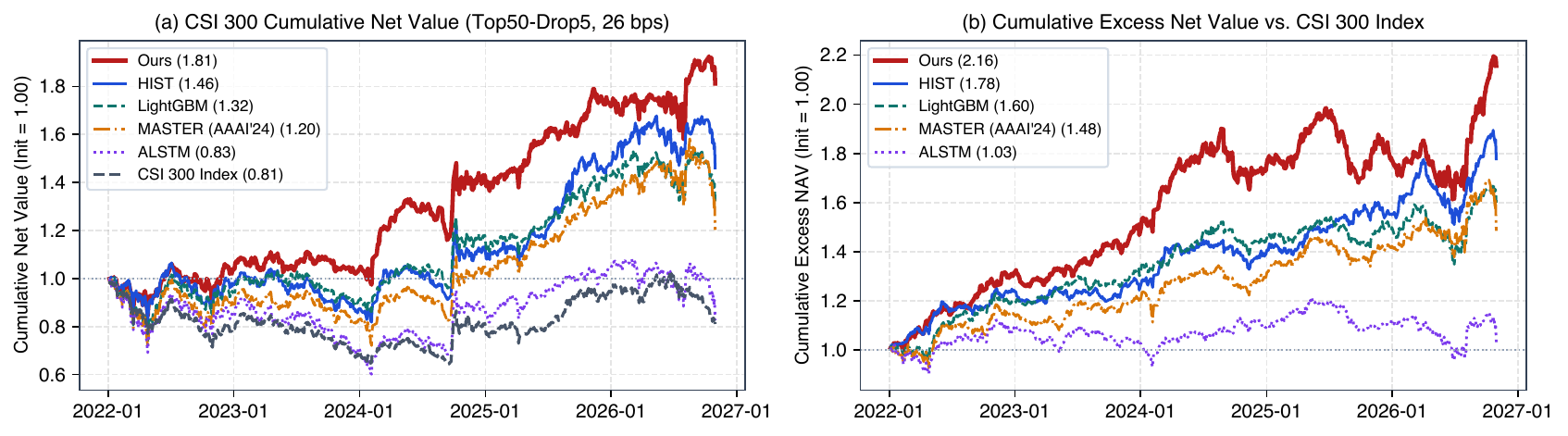}
    \caption{Out-of-sample CSI~300 trajectories (\texttt{Top50-Drop5}, 26~bps cost, 2022--2026) against representative tree (LightGBM), sequential (ALSTM), and cross-stock baselines (HIST, MASTER): (a) cumulative net value; (b) cumulative excess NAV vs.\ CSI~300.}
    \Description{Two line charts showing 2022-2026 CSI 300 cumulative net asset value and cumulative excess net value where our method reaches 1.81 NAV and 2.16 excess NAV, outperforming HIST, LightGBM, MASTER, and ALSTM.}
    \label{fig:csi300_nav}
\end{figure*}

\subsection{Log-Signature-Inspired Holding-Path Ranking Loss}
Over the tradable holding window $[t+1, t+1+H]$ ($H=5$), let $p_{i,\tau} = \ln(P_{i,t+1+\tau}/P_{i,t+1})$ ($\tau = 0, \dots, H$) denote the normalized log-price trajectory anchored at entry price $P_{i,t+1}$. Inspired by rough-path log-signature geometry~\cite{lyons2014rough, morrill2021neural}, we summarize holding trajectory quality via terminal trend return $R_i$, signed path area above the entry-to-exit chord $A_i$, and step quadratic variation (path volatility) $V_i$:
\begin{equation}
\begin{aligned}
    R_i &= p_{i,H}, \qquad
    V_i = \sum_{\tau=1}^{H} (p_{i,\tau} - p_{i,\tau-1})^2, \\
    A_i &= \frac{1}{H}\sum_{\tau=1}^{H-1} p_{i,\tau} - \frac{H-1}{2H} R_i.
\end{aligned}
\end{equation}
Here $A_i > 0$ favors convex paths that accrue gains early and hold steady, while $V_i$ penalizes jagged holding swings. We construct the cross-sectionally standardized path quality target $q_i$ ($\lambda_A = 0.5$, $\eta = 0.5$):
\begin{equation}
\begin{aligned}
    q_i &= \zscore\!\left(\frac{R_i + \lambda_A A_i}{\sqrt{V_i + c}}\right), \\
    c &= \max\!\left(\eta \operatorname{median}_{j \in \mathcal{U}}(V_j),\, 10^{-6}\right).
\end{aligned}
\label{eq:target_q}
\end{equation}
Because $q$ has zero mean and unit variance across $\mathcal{U}$, the negative Pearson IC loss takes the inner-product form and jointly supervises $z$ and $\hat{y}$:
\begin{equation}
\begin{aligned}
    \mathcal{L}_{\mathrm{rank}}(f, q) &= -\operatorname{IC}(f,q) = -\frac{1}{|\mathcal{U}|}\sum_{i \in \mathcal{U}} \zscore(f_i)\, q_i, \\
    \mathcal{L} &= \mathcal{L}_{\mathrm{rank}}(z, q) + \mathcal{L}_{\mathrm{rank}}\big(\sg(z) + d,\, q\big).
\end{aligned}
\label{eq:dual_loss}
\end{equation}
By construction, the trunk gradient $\nabla_{\theta_{\mathrm{ind}}}\mathcal{L}$ equals $\nabla_{\theta_{\mathrm{ind}}}\mathcal{L}_{\mathrm{rank}}(z, q)$, updating the individual-market trunk cleanly without cross-stock gradient noise, whereas $\nabla_{\theta_{\mathrm{peer}}}\mathcal{L}$ trains the peer residual branch exclusively on stable peer relative advantage rather than individual volatility spikes.

\section{Experiments}

\subsection{Experimental Setup and Realistic Backtest Protocol}
\textbf{Datasets \& Chronological Split.} Using dynamic point-in-time constituent universes from Qlib~\cite{yang2020qlib} (survivorship-bias-free), we evaluate on \textbf{CSI~300} and the \textbf{Full A-Share Market} ($>5{,}000$ stocks). All experiments share a strict temporal split: training \texttt{2011-04-08}--\texttt{2018-12-31}, validation \texttt{2019-01-01}--\texttt{2021-12-31} (724 days), and out-of-sample test \texttt{2022-01-05}--\texttt{2026-10-30} (1,166 days across nearly five years of bear, range-bound, and rebound regimes), purging 5-day boundary-crossing samples and fitting all scalers and pretrained weights strictly on the training split.

\textbf{Implementation Details.} The causal Transformer ($L=60$, $d_{\mathrm{model}}=64$, 3 layers, 4 heads, dropout $0.1$) is pretrained for 20 epochs (batch size $1{,}024$, AdamW $\mathrm{lr}=3\times 10^{-4}$). The main ranking model ($T_s=20$, $K=15$, $d_g=128$, latent $256$, trunk $64$, peer hidden $32$, dropout $0.15 / 0.30$) trains for up to 12 epochs (12 trading days per batch, trunk $\mathrm{lr}=2\times 10^{-4}$, peer $\mathrm{lr}=1\times 10^{-4}$), selecting checkpoints by validation path-quality IC.

\textbf{Qlib A-Share Exchange Simulator.} Alongside daily mean IC, RankIC, ICIR, and RankICIR on raw tradable 5-day returns, we run Qlib's native event-driven \texttt{AShareExchange} simulator (100M CNY initial account, close execution) enforcing: (i) zero-volume suspension locks; (ii) board-specific daily price-limit buy/sell locks ($\pm 9.5\%$ main board; $\pm 19.5\%$ STAR \texttt{SH688*} and post-Aug 2020 ChiNext \texttt{SZ300*}); (iii) 100-share buy lots; and (iv) bilateral $0.03\%$ commission (5 CNY min) plus $10\text{ bps}$ slippage per side (\textbf{26~bps} round-trip cost). Portfolios use equal-weighted turnover-controlled \texttt{TopK-DropM} ($M=0.1K$: \texttt{Top50-Drop5} on CSI~300, \texttt{Top100-Drop10} on Full Market), plus \texttt{Top50-Hold5d} on CSI~300.

\begin{figure*}[t]
    \centering
    \includegraphics[width=0.92\textwidth]{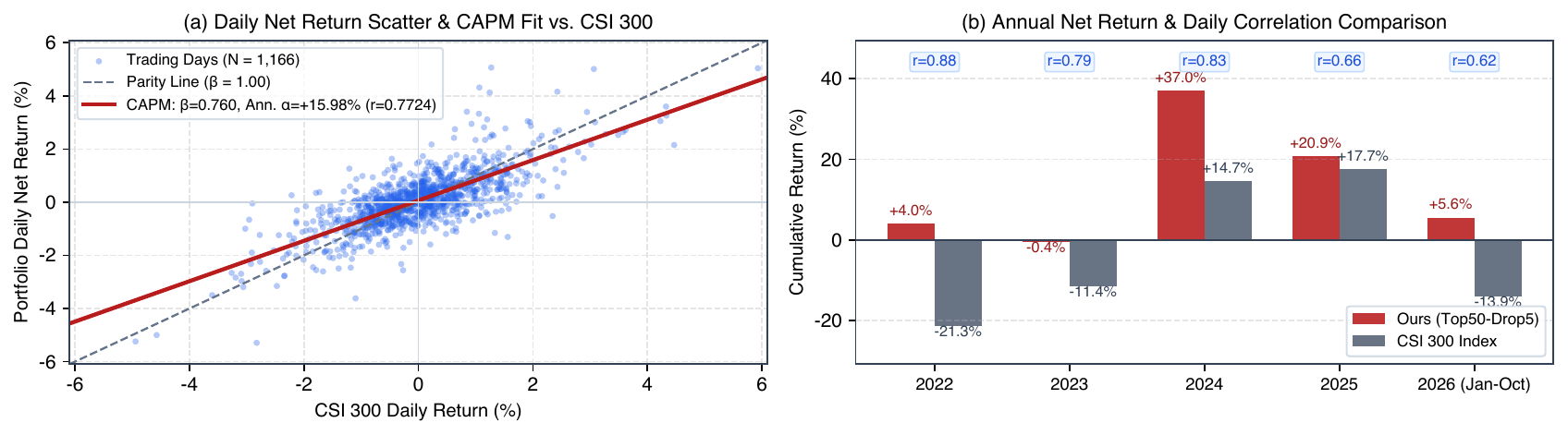}
    \caption{CAPM exposure and yearly robustness of \texttt{Top50-Drop5} vs.\ CSI~300: (a) daily net return scatter ($N=1{,}166$) and OLS CAPM fit ($\beta = 0.760$, annualized $\alpha = +15.98\%$); (b) annual cumulative net return and daily return correlation $r$.}
    \Description{Scatter plot with CAPM regression line vs CSI 300 daily returns and grouped bar chart comparing annual cumulative returns from 2022 to 2026.}
    \label{fig:csi300_corr}
\end{figure*}

\subsection{Main Comparison on CSI 300}
Table~\ref{tab:csi300_main} and Figure~\ref{fig:csi300_nav} compare our method against eight baselines covering gradient-boosted trees (LightGBM~\cite{ke2017lightgbm}), sequential/Transformer models (GRU~\cite{cho2014learning}, ALSTM~\cite{qin2017dual}, Transformer~\cite{vaswani2017attention}, PatchTST~\cite{nie2023time}), and cross-stock architectures (DTML~\cite{yoo2021accurate}, HIST~\cite{xu2021hist}, MASTER~\cite{li2024master}). Standalone recurrent/attention models trail LightGBM (RankIC $+0.0560$) due to severe daily noise overfitting, while coupled cross-stock models HIST ($+0.0590$) and MASTER ($+0.0640$) provide moderate gains. Our decoupled framework achieves the highest test IC ($\mathbf{+0.0626}$) and RankIC ($\mathbf{+0.0817}$, $+27.7\%$ relative to MASTER). In realistic 26~bps Qlib trading against a $-2.75\%$/yr declining index, \texttt{Top50-Drop5} delivers $\mathbf{+13.63\%}$ annualized net return ($\mathbf{+16.38\%}$ excess, IR $\mathbf{1.39}$, Sharpe $\mathbf{0.79}$, $19.7\%$ two-way turnover), beating the strongest baseline HIST by $+4.23\%$/yr while cutting maximum drawdown to $\mathbf{-16.27\%}$ (vs.\ $-24.53\%$ for HIST and $-32.29\%$ for MASTER). Under \texttt{Top50-Hold5d}, our method similarly leads at $\mathbf{+6.93\%}$ net return.

\begin{table}[!ht]
\centering
\caption{Annual return breakdown, daily correlation $r$, and CAPM $\beta$ of \texttt{Top50-Drop5} vs.\ CSI~300 (\texttt{SH000300}, 2022--2026).}
\label{tab:csi300_yearly}
\resizebox{\columnwidth}{!}{%
\begin{tabular}{@{}lcccccc@{}}
\toprule
\textbf{Period} & \textbf{Days} & \textbf{CSI300} & \textbf{Ours} & \textbf{Excess} & \textbf{Corr.\ $r$} & \textbf{CAPM $\beta$} \\
\midrule
2022 & 241 & $-21.27\%$ & $\mathbf{+4.02\%}$ & $\mathbf{+31.64\%}$ & $+0.8796$ & $0.914$ \\
2023 & 242 & $-11.38\%$ & $\mathbf{-0.41\%}$ & $\mathbf{+11.74\%}$ & $+0.7871$ & $0.675$ \\
2024 & 242 & $+14.68\%$ & $\mathbf{+37.05\%}$ & $\mathbf{+18.61\%}$ & $+0.8303$ & $0.825$ \\
2025 & 243 & $+17.66\%$ & $\mathbf{+20.90\%}$ & $\mathbf{+1.67\%}$ & $+0.6633$ & $0.533$ \\
2026 (Jan--Oct) & 198 & $-13.92\%$ & $\mathbf{+5.58\%}$ & $\mathbf{+21.55\%}$ & $+0.6165$ & $0.674$ \\
\midrule
\textbf{Full Sample} & \textbf{1166} & $\mathbf{-18.96\%}$ & $\mathbf{+81.24\%}$ & $\mathbf{+115.62\%}$ & $\mathbf{+0.7724}$ & $\mathbf{0.760}$ \\
\bottomrule
\end{tabular}%
}
\end{table}

\begin{table*}[t]
\centering
\caption{Full A-Share Market ($>5{,}000$ stocks, 2022--2026, 26~bps cost) under full-market training (Exp.\ II) and zero-shot transfer from CSI~300 (Exp.\ III). Full-market equal-weight (EW) benchmark: $+5.90\%$ annualized return ($-40.48\%$ MaxDD).}
\label{tab:allmarket}
\resizebox{\textwidth}{!}{%
\begin{tabular}{@{}llccccccccc@{}}
\toprule
\textbf{Setting} & \textbf{Portfolio} & \textbf{IC} & \textbf{RankIC} & \textbf{ICIR} & \textbf{RankICIR} & \textbf{Ann. Ret} & \textbf{Exc (EW)} & \textbf{Exc (CSI300)} & \textbf{Sharpe} & \textbf{MaxDD} \\
\midrule
\multirow{3}{*}{Exp.\ II: Full-Market Train $\to$ Test} & \texttt{Top50-Drop5} & \multirow{3}{*}{$+0.0634$} & \multirow{3}{*}{$\mathbf{+0.0974}$} & \multirow{3}{*}{$+0.4694$} & \multirow{3}{*}{$\mathbf{+0.6326}$} & $+21.05\%$ & $+15.15\%$ & $+23.80\%$ & $0.93$ & $\mathbf{-33.45\%}$ \\
 & \texttt{Top100-Drop10} & & & & & $\mathbf{+23.56\%}$ & $\mathbf{+17.66\%}$ & $\mathbf{+26.31\%}$ & $\mathbf{1.04}$ & $-34.62\%$ \\
 & \texttt{Top200-Drop20} & & & & & $+23.21\%$ & $+17.32\%$ & $+25.96\%$ & $0.99$ & $-36.41\%$ \\
\midrule
\multirow{3}{*}{Exp.\ III: CSI~300 Train $\to$ Full-Mkt} & \texttt{Top50-Drop5} & \multirow{3}{*}{$+0.0486$} & \multirow{3}{*}{$+0.0839$} & \multirow{3}{*}{$+0.3602$} & \multirow{3}{*}{$+0.5366$} & $+19.52\%$ & $+13.62\%$ & $+22.27\%$ & $0.81$ & $-39.15\%$ \\
 & \texttt{Top100-Drop10} & & & & & $+19.71\%$ & $+13.81\%$ & $+22.46\%$ & $0.82$ & $-39.77\%$ \\
 & \texttt{Top200-Drop20} & & & & & $+18.16\%$ & $+12.26\%$ & $+20.90\%$ & $0.75$ & $-38.31\%$ \\
\bottomrule
\end{tabular}%
}
\end{table*}

\begin{figure*}[t]
    \centering
    \includegraphics[width=0.92\textwidth]{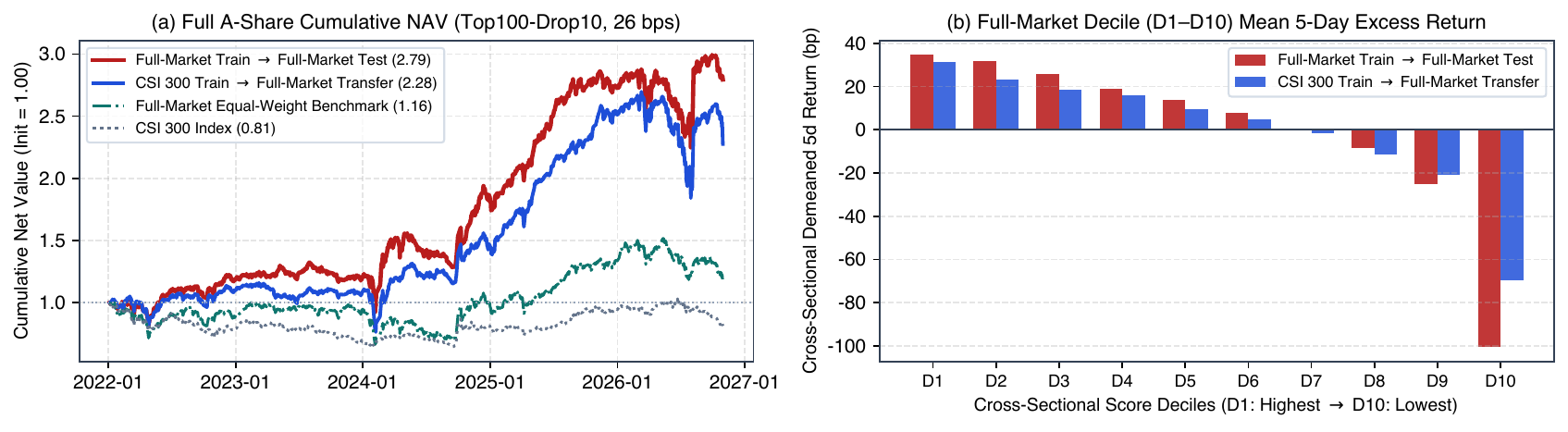}
    \caption{Full A-share market ($>5{,}000$ stocks, 2022--2026): (a) \texttt{Top100-Drop10} cumulative net value (26~bps cost) for full-market training (Exp.\ II) and zero-shot CSI~300 transfer (Exp.\ III); (b) decile ($D_1$--$D_{10}$) mean demeaned 5-day excess return (bp).}
    \Description{Cumulative net asset value curves on over 5,000 full A-share stocks and decile D1 to D10 bar chart showing monotonic decay of 5-day excess returns.}
    \label{fig:allmarket}
\end{figure*}

\subsection{Market Exposure and Yearly Robustness}
Table~\ref{tab:csi300_yearly} and Figure~\ref{fig:csi300_corr} report an OLS CAPM regression~\cite{sharpe1964capital} ($r_{p,t} = \alpha_d + \beta r_{m,t} + \varepsilon_t$) of daily portfolio net returns against CSI~300. As a fully invested long-only constituent portfolio, daily returns show moderate index correlation ($r = +0.7724$) with defensive market exposure $\mathbf{\beta = 0.760}$ due to holding-path volatility suppression, yielding an annualized CAPM alpha of $\mathbf{\alpha = +15.98\%}$. Positive excess returns are achieved in all five calendar years, including absolute net gains during the 2022 ($+4.02\%$ vs.\ $-21.27\%$) and 2026 ($+5.58\%$ vs.\ $-13.92\%$) downturns, compounding to $+81.24\%$ net return vs.\ $-18.96\%$ for CSI~300.

\subsection{Full-Market Scaling and Zero-Shot Transfer}
Because our model uses stock-ID-free price-volume dynamics and $O(NK)$ correlation-based peer retrieval, it scales directly to $>5{,}000$ A-share stocks (Table~\ref{tab:allmarket} and Figure~\ref{fig:allmarket}). Training end-to-end on the full market (\textbf{Exp.\ II}) elevates test RankIC to $\mathbf{+0.0974}$ (RankICIR $\mathbf{+0.6326}$) and yields $\mathbf{+23.56\%}$ annualized net return under \texttt{Top100-Drop10} (Sharpe $\mathbf{1.04}$, $+17.66\%$ excess over full-market EW). Furthermore, applying scalers and weights trained and validated \emph{exclusively on CSI~300} directly to all $>5{,}000$ stocks (\textbf{Exp.\ III}, $>90\%$ unseen small/mid-cap stocks) retains RankIC $\mathbf{+0.0839}$, $+19.71\%$ annualized net return, and strict monotonic decay across deciles $D_1$--$D_{10}$ (Figure~\ref{fig:allmarket}b), confirming universal trajectory and peer-divergence learning.

\begin{table}[!ht]
\centering
\caption{Ablation and peer-falsification results on CSI~300 (Panel A) and Full-Market / Transfer universes (Panel B), showing IC, RankIC, Top-50 5d excess (bp), and $D_1$--$D_{10}$ spread (bp).}
\label{tab:ablation}
\resizebox{\columnwidth}{!}{%
\begin{tabular}{@{}lcccc@{}}
\toprule
\textbf{Model Variant} & \textbf{IC} & \textbf{RankIC} & \textbf{Top50} & \textbf{$D_1$--$D_{10}$} \\
\midrule
\multicolumn{5}{@{}l}{\textit{Panel A: Controlled Component Ablations on CSI~300}} \\
Full Decoupled Framework & $\mathbf{+0.0607}$ & $+0.0817$ & $\mathbf{+34.30}$ & $\mathbf{+80.04}$ \\
w/o Peer Residual ($z_i$ only) & $+0.0451$ & $+0.0573$ & $+17.43$ & $+60.70$ \\
w/o Stop-Grad.\ (Coupled Peer) & $+0.0574$ & $+0.0776$ & $+33.33$ & $+76.64$ \\
w/o Dual Detach (Full Coupled) & $+0.0597$ & $\mathbf{+0.0830}$ & $+28.85$ & $+76.53$ \\
w/o Path Target (Raw 5d Ret.) & $+0.0542$ & $+0.0615$ & $+23.93$ & $+72.73$ \\
w/o Market Context State $m$ & $+0.0533$ & $+0.0794$ & $+30.74$ & $+68.84$ \\
Random Peers ($\mathcal{N}_{\mathrm{rand}}$) & $+0.0518$ & $+0.0684$ & $+23.86$ & $+70.00$ \\
Bare End-to-End Alpha158 GRU & $+0.0439$ & $+0.0493$ & $+14.77$ & $+51.00$ \\
\midrule
\multicolumn{5}{@{}l}{\textit{Panel B: Peer Residual \& Falsification on Full Market ($>5{,}000$ Stocks)}} \\
Exp.\ II Full (Co-Moving Peers) & $\mathbf{+0.0634}$ & $\mathbf{+0.0974}$ & $\mathbf{+37.04}$ & $\mathbf{+135.15}$ \\
Exp.\ II w/o Peer Residual ($z_i$) & $+0.0607$ & $+0.0935$ & $+25.83$ & $+128.84$ \\
Exp.\ II Random Peers ($\mathcal{N}_{\mathrm{rand}}$) & $+0.0598$ & $+0.0909$ & $+29.35$ & $+124.94$ \\
\cmidrule(lr){1-5}
Exp.\ III Transfer Full Model & $\mathbf{+0.0486}$ & $\mathbf{+0.0839}$ & $\mathbf{+34.94}$ & $\mathbf{+101.03}$ \\
Exp.\ III w/o Peer Residual ($z_i$) & $+0.0448$ & $+0.0775$ & $+26.92$ & $+96.67$ \\
Exp.\ III Random Peers ($\mathcal{N}_{\mathrm{rand}}$) & $+0.0426$ & $+0.0717$ & $+24.11$ & $+92.16$ \\
\bottomrule
\end{tabular}%
}
\end{table}

\subsection{Ablation and Falsification Study}
Table~\ref{tab:ablation} verifies each key component: (1) \textbf{Co-moving peer residual}: removing $d_i$ drops CSI~300 RankIC from $+0.0817$ to $+0.0573$ (Top-50 $+34.30 \to +17.43\text{ bp}$), while replacing return-correlated peers with random peers $\mathcal{N}_{\mathrm{rand}}$ degrades RankIC across CSI~300 ($+0.0684$), Full Market ($+0.0909$), and Transfer ($+0.0717$, worse than omitting peers at $+0.0775$), proving $d_i$ captures genuine co-movement divergence; (2) \textbf{Gradient isolation}: removing stop-gradient barriers lowers Top-50 excess return to $+28.85\text{ bp}$ (full coupled) and RankIC to $+0.0776$ (peer coupled), confirming that gradient decoupling preserves top-quantile selection sharpness; (3) \textbf{Holding-path target \& market context}: replacing $q_i$ with raw 5-day return cuts RankIC to $+0.0615$ and Top-50 excess to $+23.93\text{ bp}$, while removing market state $m$ reduces IC to $+0.0533$ and $D_1$--$D_{10}$ spread to $+68.84\text{ bp}$.

\section{Limitations and Future Work}
On pure small-cap universes (e.g., CSI~1000), our strategy's annualized excess return is under $+10\%$---more modest than on CSI~300. This reflects an inherent trade-off of the path-volatility denominator $\sqrt{V_i + c}$ in Eq.~\eqref{eq:target_q}: in large-cap stocks, sharp short-term volatility is predominantly noise, so penalizing $V_i$ cleanly isolates persistent trend and peer-divergence signals; in small-cap stocks, however, high returns often coincide with high volatility, making uniform volatility suppression conservative and limiting upside elasticity. Moreover, our current experiments use a static 2011--2018 training window; incorporating rolling retraining~\cite{zhao2023doubleadapt} can improve adaptation to shifting volatility regimes. Future work will explore: (1) combining tree-based factor mining (e.g., XGBoost~\cite{chen2016xgboost}) at the input layer to synthesize nonlinear factor interactions beyond public Alpha158; and (2) integrating intraday price-volume microstructure features to drive daily-frequency trading with higher elasticity across market-cap tiers.

\section{Conclusion}
Using strictly public daily Alpha158 factors and raw OHLCV candlestick series, we proposed a cross-sectional stock selection framework that decouples individual-market sustained trend modeling from return-correlated peer residual estimation in both architecture and backward gradient flow, unified by a log-signature-inspired holding-path ranking loss. Realistic 2022--2026 event-driven Qlib backtests with A-share institutional constraints and 26~bps transaction costs demonstrate substantial gains on CSI~300, seamless scalability to $>5{,}000$ full-market stocks, and robust zero-shot cross-universe transferability.

\bibliographystyle{ACM-Reference-Format}
\bibliography{references}

\end{document}